\documentclass[runningheads]{llncs}
\usepackage[T1]{fontenc}
\usepackage{graphicx}
\usepackage{times}
\usepackage{soul}
\usepackage{url}
\usepackage[hidelinks]{hyperref}
\usepackage[utf8]{inputenc}
\usepackage[small]{caption}
\usepackage{graphicx}
\usepackage{amsmath, amssymb}
\usepackage{booktabs}
\usepackage{algorithm}
\usepackage{algorithmic}
\usepackage[switch]{lineno}
\usepackage[misc]{ifsym}
\usepackage{tabularray}
\usepackage{rotating}
\usepackage{makecell}
\usepackage{xcolor}
\usepackage{adjustbox}
\usepackage{multirow}

\floatname{algorithm}{Mechanism}

\begin{document}
\title{Inefficiency of Voting Mechanisms in a Metric Space \thanks{This paper has been accepted for the 20th International Conference on Algorithmic Aspects in Information and Management (AAIM 2026).}}
\author{Xin Chen\inst{1}\orcidID{0000-0003-4157-7888} \and
Suning Gong\inst{2}$^{(\textrm{\Letter})}$\orcidID{0009-0007-1422-9155} \and
Qizhi Fang\inst{1} \and
Qingqin Nong\inst{1}\orcidID{0000-0002-0895-7793}
} 
\authorrunning{X. Chen et al.}
\institute{Ocean University of China, Qingdao 266100,  China\\
\email{chenxin1403@ouc.edu.cn, sngong@qdu.edu.cn, qfang@ouc.edu.cn, qqnong@ouc.edu.cn}\\
\and School of Mathematical and Statistics, Qingdao University, Qingdao 266071, China 
}
\maketitle              % typeset the header of the contribution
\begin{abstract}
Voting in metric spaces is a fundamental framework in computational social choice that models collective decision-making among
$n$ voters and $m$ candidates embedded in a shared {\it metric space}. 
Relaxing the classic assumption of full ordinal preferences,
we study voting {\it mechanisms} that rely on limited information, specifically single-candidate ballots. 
In this setting, strategic voters report a single candidate, and the mechanism aggregates these ballots to select a winning candidate. 
We focus on exploring voting mechanisms
that guarantee the existence of (pure) {\it Nash equilibria} for every instance,
and quantifying their efficiency via bounds on the {\it Price of Anarchy} (PoA) and {\it Price of Stability} (PoS). 
Specifically, 
we establish tight bounds of $2n-1$ on the PoA and $3$ on the PoS for deterministic mechanisms. 
Furthermore, for randomized mechanisms,
we provide a general PoA upper bound of $3-2/n$. 
For the special case of two candidates, 
we improve this bound to $2$ which matches the corresponding PoA lower bound. 
Finally, we show that the PoS for randomized mechanisms also admits a tight bound of $2$.

\end{abstract}
\section{Introduction}

Voting is a fundamental primitive for aggregating individual preferences into a collective decision~\cite{zwicker2016introduction}.
A voting {\it mechanism} (or a voting rule) maps the ballots reported by strategic voters (or agents) to a winning candidate. 
To capture spatial scenarios~\cite{armstrong2020analyzing}, 
a prominent approach is to embed both voters and candidates into a metric 
space, defining each voter's cardinal cost for a candidate as the distance between them~\cite{anshelevich2018approximating}.
This metric framework has garnered significant attention in a series of recent papers~\cite{charikar2024breaking,anshelevich2025improved,goel2025metric}. 

One of the critical components in voting mechanism design is the elicitation of ballots from strategic voters.
Most prior work~\cite{anshelevich2021ordinal,charikar2024breaking} has focused on settings where voters submit linear orders over candidates. 
However, eliciting such detailed preference information imposes a computational burden on the mechanism while also posing privacy risks. 
Inspired by~\cite{feldman2016voting,chen2020favorite}, 
we study metric voting under limited information, specifically {\it single-candidate ballots}. 
In our settings, voters report only one candidate, and
 the mechanism aggregates these ballots to select a winning candidate. 

Since mechanisms induce games among voters, assuming truthfulness is often restrictive~\cite{gibbard1973manipulation,filos2022pareto,amanatidis2024allocating}. 
Consequently, we adopt the relaxed requirement of (pure) Nash equilibrium. 
Given a voting mechanism and an instance, a Nash equilibrium describes a stable state where no voter can decrease their cost by unilaterally deviating to a different strategy. 
Our primary goal is to investigate whether there exist voting mechanisms that have  Nash equilibria for every instance.

To evaluate the performance of these voting mechanisms, we further study the standard inefficiency metrics of the {\it Price of Anarchy} (PoA,~\cite{koutsoupias1999worst}) and the {\it Price of Stability} (PoS,~\cite{anshelevich2008price}). 
These metrics quantify the suboptimality of the social objective at the worst-case and best-case Nash equilibria, respectively. 

\paragraph{Our Contributions.} 
We consider single-winner voting in general metric spaces, where candidate locations  are public, while voter locations are private.
Each voter casts a single-candidate ballot and acts strategically to minimize her cost, which is defined as the distance to the winning candidate.
The social objective is to minimize the total cost of voters. 
In this setting, we establish PoA and PoS bounds for voting mechanisms (summarized in Table~\ref{tab1}).

In Section~\ref{section2}, we demonstrate that the well-known Plurality mechanism \cite{aziz2019computational} always admits Nash equilibria for every instance, but it has an unbounded PoA. 
To explore more efficient mechanisms, 
we introduce the property of unanimity and show that  
it is a necessary condition for any voting mechanism with a bounded PoA (Lemma~\ref{lemma2}). 

In Section~\ref{section3}, we focus on deterministic  mechanisms. 
We investigate that the PoA of any such mechanism on $n$ voters is at least $2n-1$ (Theorem~\ref{th1}) by constructing delicate instances.
This bound is tightly achieved by the Dictatorship mechanism (Theorem~\ref{th2}).
However, the Dictatorship  mechanism performs poorly in terms of PoS (Remark~\ref{remark1}). 
Furthermore, we establish a tight PoS bound of $3$ (Theorems~\ref{th3}\&\ref{th4}),  with the lower bound derived from two-candidate instances and the upper bound achieved by the Plurality+Dictatorship mechanism.

In Section~\ref{section4}, we turn our attention to randomized mechanisms. 
We show that 
the Randomized-Dictatorship mechanism \cite{feldman2016voting} provides a general  PoA upper bound of $3-2/n$ (Theorem~\ref{th7}).  
In the two-candidate setting, we explore the Piecewise mechanism to achieve a tight PoA bound of $2$ (Theorem~\ref{th6}), which matches the lower bound (Corollary~\ref{cor1}).
Additionally, we establish a general tight PoS bound of $2$ by 
 Theorems~\ref{th5}\&\ref{th8}. 

\begin{table}[h]
\centering
\caption{A summary of our results.}
\label{tab1}
\begin{tabular}{llrcr}
\toprule
Mechanisms & \multicolumn{2}{c}{Price of Anarchy} & \multicolumn{2}{c}{~~Price of Stability~~}\\
\midrule
\multirow{2}{*}{Deterministic~~} & LB: $2n-1$ & \color{blue}(\small Thm.\ref{th1})& ~~LB: $3$ & \color{blue}{\small(Thm.\ref{th3})} \\
                      & UB: $2n-1$ & \color{blue}{\small(Thm.\ref{th2})}  & ~~UB: $3$ & \color{blue}{\small(Thm.\ref{th4})} \\
\midrule
\multirow{3}{*}{Randomized~~} & LB: $2$ & {\color{blue}\small(Cor.\ref{cor1})} & ~~LB: $2$ & \color{blue}{\small(Thm.\ref{th5})}\\
  & UB: $2$ on $m=2$~~  & \color{blue}{\color{blue}\small(Thm.\ref{th6})}  & \multirow{2}{*}{~~UB: $2$} & \multirow{2}{*}{\color{blue}\small (Thm.\ref{th8})}\\
& UB: $3-\frac{2}{n}$ & {\color{blue}\small(Thm.\ref{th7})}  &  &  \\
\bottomrule
\end{tabular}

\end{table}

\paragraph{Related Work.}

Strategic voting has been extensively researched in algorithmic mechanism design, such as the well-known Hotelling-Downs model~\cite{hotelling1929stability,downs1957economic} and the seminal Gibbard-Satterthwaite theorem~\cite{gibbard1973manipulation}.
Voting in metric spaces was initiated by~\cite{anshelevich2015approximating} which studied the distortion of mechanisms. 
Later,~\cite{feldman2016voting} proposed three categories (voting, ranking and location) of mechanisms which differ in the input structure, and explored the truthfulness (dominant strategies). 
While we distinguish our analysis by adopting a weaker equilibrium notion (Nash equilibrium) and studying inefficiency bounds.

Analysis of Nash euqilibria in voting mechanisms is challenging due to the the existence and multiplicity~\cite{meir2010convergence,elkind2016complexity}. 
To quantify the efficiency of Nash equilibria,
previous works have
introduced dynamic PoA for positional scoring mechanisms~\cite{branzei2013bad}  and
applied the PoA to analyze plurality and majority judgment mechanisms~\cite{bailey2024impact}. 
In addition to finding specific mechanisms with desirable values of the PoA and the PoS, we establish the corresponding lower bounds applicable to all voting mechanisms.

\section{Model}\label{section2}

Let $\mathrm{\Omega} = (S, d)$ be a metric space, where $S$ is a non-empty set and 
$d: S\times S \rightarrow \mathbb{R}_{\geq 0}$ is a metric on $S$ satisfying non-negativity, symmetry, and the triangle inequality. 
We consider a voting problem with  a set of candidates $C =[m]$ and a set of voters $V =[n]$.
Each candidate $j\in C$ is associated with a distinct public location $y_j\in S$. 
Each voter $i\in V$ has a private location $x_i\in S$,  referred to as her type. 
The location profile of all voters is denoted by $\mathbf{x} = (x_1,\ldots, x_n)$. 
In our setting, voters are strategic agents who submit single-candidate ballots. 
A strategy profile $\mathbf{s} = (s_1, \ldots, s_n)$ 
assigns each voter $i$ a reported candidate 
 $s_i \in C$ which need not correspond to her true location $x_i$.  
Denote by $(s'_i, \mathbf{s}_{-i})$ the strategy profile obtained from $\mathbf{s}$ if voter $i$ deviates to $s'_i\in C$.
For notation convenience, we use $y_j$ to denote both  candidate $j$ and  its location, and 
use $C$ to denote both the candidate set and the set of candidate locations.

A voting mechanism $\mathcal{M}$ takes a strategy profile $\mathbf{s}$  as input. 
Specifically, a {\it deterministic} mechanism $\mathcal{M}: C^{n} \rightarrow C$ maps the input to a deterministic winning candidate, whereas a {\it randomized} mechanism $\mathcal{M}: C^n \rightarrow \mathcal{P}(C)$ outputs a probability distribution over candidates. 
We assume that the mechanism designer has full knowledge of the metric space $\mathrm{\Omega}$ and the candidate locations
$\{y_j\}_{j\in C}$, but does not know the location profile of all voters.

Consider an instance $(C, \mathbf{x})$.  
Let $\mathcal{M}$ be a voting (deterministic) mechanism and let $\mathbf{s}$ be a strategy profile.
For any voter $i$, her cost is defined to be the distance to the outcome $\mathcal{M}(\mathbf{s})$, i.e, 
$cost_{x_i} (\mathcal{M}, \mathbf{s}) = d(\mathcal{M}(\mathbf{s}), x_i)$. 
If $\mathcal{M}$ is randomized, 
her cost will be the expected distance, i.e.,
$cost_{x_i} (\mathcal{M}, \mathbf{s}) = \mathbb{E}_{y\sim \mathcal{M}(\mathbf{s})} [d(y, x_i)]$. 
Voters aim to minimize their costs by  reporting single-candidate ballots.  
To explore stable solutions, we adopt the classic (pure) Nash equilibria.

\begin{definition}\label{ne}
A strategy profile $\mathbf{s}$ is said to be a Nash equilibrium of $\mathcal{M}$ under $\mathbf{x}$ if no voter $i$ can benefit by unilaterally deviating to any $s'_i\in C$, i.e.,
\begin{equation*}
cost_{x_i} (\mathcal{M}, (s'_i, \mathbf{s}_{-i})) \geq cost_{x_i} (\mathcal{M}, \mathbf{s}), \quad \forall i, \forall s'_i. 
\end{equation*}
\end{definition}
It is worth noting that Nash equilibria do not necessarily to exist.
Following the related literature (see, e.g.,~\cite{filos2022pareto}), 
we study \textit{voting mechanisms} that
guarantee the existence of Nash equilibria for all instances.
Formally, a \textit{voting mechanism} $\mathcal{M}$ satisfies that 
$Q_{\mathbf{x}} \neq \emptyset$ for every instance $(C,\mathbf{x})$, where $Q_\mathbf{x}$ consists of all Nash equilibria of $\mathcal{M}$ under $\mathbf{x}$. 

Our objective is to design voting mechanisms that minimize the social cost, i.e., 
\begin{equation*}
SC(\mathcal{M}(\mathbf{s}), \mathbf{x}) = \sum_{i\in V} cost_{x_i} (\mathcal{M}, \mathbf{s}). 
\end{equation*}
Let $\mbox{OPT}(\mathbf{x})$ denote the optimum social cost, i.e., $\mbox{OPT}(\mathbf{x}) = \min_{z\in C} SC(z, \mathbf{x})$. 
To quantify the efficiency resulting from Nash equilibria, we study both  the Price of Anarchy (PoA) and the Price of Stability (PoS), i.e., 
\begin{equation*}
\mbox{PoA}(\mathcal{M}) = \sup_{\mathbf{x}}\frac{\sup_{\mathbf{s}\in Q_{\mathbf{x}}}SC(\mathcal{M}(\mathbf{s}), \mathbf{x})}{\mbox{OPT}(\mathbf{\mathbf{x}})},
\end{equation*}
\begin{equation*}
\mbox{PoS}(\mathcal{M}) = \sup_{\mathbf{x}}\frac{\inf_{\mathbf{s}\in Q_{\mathbf{x}}}SC(\mathcal{M}(\mathbf{s}), \mathbf{x})}{\mbox{OPT}(\mathbf{\mathbf{x}})}.
\end{equation*}

\subsection{Plurality and Unanimity}

We now consider a natural Plurality mechanism (see Mechanism~\ref{mech1}), which selects a winning candidate with the maximum score, breaking ties in favor of the smallest index. 
For any strategy profile $\mathbf{s}$, 
the score of $y$ under $\mathbf{s}$ is defined as $score_{\mathbf{s}} (y) = \delta_\mathbf{s}(y)$, where $\delta_{\mathbf{s}} (y) = |\{i\in V: s_i = y\}|$ denote the number of voters supporting candidate $y$ in $\mathbf{s}$. 

Based on Aziz et al.~\cite{aziz2019computational}, the Plurality mechanism always admits an equilibrium where all voters report the same alternative. It implies that the Plurality mechanism has an unbounded Price of Anarchy.
Thus, we identify a desirable property, {\it unanimity}, for bounding the PoA of voting mechanisms. 
A mechanism $\mathcal{M}$ is \textit{unanimous} if for any identical location profile $\mathbf{x} = (\bar{y})_{i\in[n]}$ where each $x_i = \bar{y} \in C$, every Nash equilibrium $\mathbf{s}$ of $\mathcal{M}$ under $\mathbf{x}$  satisfies $\mathcal{M} (\mathbf{s}) = \bar{y}$.

\begin{algorithm}[tb]
    \caption{Plurality (with the smallest index)}
    \label{mech1}
    \textbf{Input}: $C = \{y_1, \ldots, y_m\}$, $V=[n]$, and $\mathbf{s} = (s_1, \ldots, s_n)$\\
    %\textbf{Parameter}: Optional list of parameters\\
    \textbf{Output}: the outcome $\mathcal{M}_{\rm S}(\mathbf{s})$
    \begin{algorithmic}[1] %[1] enables line numbers
        \FOR{each candidate $y\in C$}
        \STATE Compute the score of $y$, i.e., $score_{\mathbf{s}}(y) =  \delta_{\mathbf{s}} (y)$;
        \ENDFOR
        \STATE Let $y_{\max} \in \arg\max_{y\in C} score_{\mathbf{s}} (y)$, ties are broken by selecting the candidate with the smallest index. 
        \STATE  Choose the winning candidate $\mathcal{M}_{\rm S}(\mathbf{s}) = y_{\max}$. 
    \end{algorithmic}
\end{algorithm}

\begin{lemma}\label{lemma2}
Any deterministic or randomized mechanism $\mathcal{M}$ with bounded $\rm{PoA}$ must be unanimous.  
\end{lemma}

\begin{proof}
Let $\mathcal{M}$ be a voting mechanism with bounded PoA. 
Consider any instance with a candidate set $C = \{y_1, \ldots, y_m\}$ 
and an identical location profile $\mathbf{x} = (y_1)_{i\in[n]}$. 
Let $\mathbf{s}$ be any Nash equilibrium of $\mathcal{M}$ under $\mathbf{x}$. 
Notice that the outcome $\mathcal{M}(\mathbf{s})$ can be referred as a probability distribution over $C$. 
Thus, $SC(\mathcal{M}(\mathbf{s}), \mathbf{x}) = \sum_{i\in [n]} cost_{x_i}(\mathcal{M}, \mathbf{s}) = \sum_{i\in[n]}\mathbb{E}_{y\sim \mathcal{M}(\mathbf{s})} d(y, x_i) \geq 0$, but $\mbox{OPT}(\mathbf{x}) = 0$. 
Since $\mathcal{M}$ has bounded PoA, we have $SC(\mathcal{M}(\mathbf{s}), \mathbf{x}) = 0$. 
Combining with the non-negativity of $d(\cdot, \cdot)$, 
$p_1 (\mathbf{s}) = 1$ and $p_j(\mathbf{s}) = 0$ for any other $j\neq 1$, implying that $\mathcal{M}(\mathbf{s})$ deterministically selects  $y_1$.
Thus, any $\mathcal{M}$ with bounded PoA must be unanimous. 
\qed
\end{proof}

\section{Deterministic Mechanisms}\label{section3}

In this section we focus on deterministic voting mechanisms and analyze their tight PoA and PoS bounds.

\subsection{Lower and Upper Bounds on the PoA}

We begin by establishing a lower bound of PoA for all deterministic voting mechanisms.

\begin{theorem}\label{th1}
For any deterministic mechanism $\mathcal{M}$, the 
Price of Anarchy of $\mathcal{M}$ on $n$ voters is at least 
$2n -1$. 
\end{theorem}

\begin{proof}
Consider an instance $(C, \mathbf{x})$ with $n$ candidates and $n$ voters. 
Let $C = \{y_1,\ldots, y_n\}$ and $\mathbf{x} = (x_1, \ldots, x_n)$. 
Specifically, for the locations of candidates, we define
$ d(y_1, y_2) = \cdots = d(y_{n-1}, y_n) = d(y_n, y_1) = \min_{y\neq y'} d(y, y')$. 
For each voter $i\in [n]$, we define her location $x_i$ as follows, 
\begin{equation}\label{eq1}
     d(y_i, x_i) < d(y_{i\oplus1}, x_i) < \cdots < d(y_{i\oplus (n-1)}, x_i),
\end{equation}
where $\oplus$ is an operator such that for all $i, k \in [n]$, 
\begin{equation*}
   i \oplus k =
\begin{cases}
~n,       \qquad\qquad\qquad~~~ \text{if~} i + k = n; \\
(i + k) \mod n, \quad \text{otherwise},
\end{cases}  
\end{equation*}
which means that voter $i$ most prefers candidate $y_i$ and least prefers candidate $y_{i \oplus (n-1)}$. 
This operator $\oplus$ therefore induces a structured cyclic conflict among voters, which later enables us to identify the unique voter who may be capable of changing the outcome.

Let $\mathbf{s} = (s_1, \ldots, s_n)$ denote any Nash equilibrium of $\mathcal{M}$ under $\mathbf{x}$.  Suppose w.l.o.g. that $\mathcal{M}(\mathbf{s}) = y_t$, where $y_t$ is the location of the winning candidate. 
To characterize the outcome induced by $\mathcal{M}$,
we focus on the essential voters w.r.t. $\mathcal{M}(\mathbf{s})$, i.e., 
\begin{equation}\label{eq2}
T_\mathbf{s} = \{ i\in[n] \mid \exists s'_i, ~s.t.,~ \mathcal{M} (s'_i, \mathbf{s}_{-i}) = y_{t \oplus (n-1)} \}.
\end{equation}
Each essential voter $i\in T_{\mathbf{s}}$ can induce a different outcome $y_{t \oplus(n-1)}$ by by unilaterally deviating to some $s'_i\in C$. 
Notice that the index $t$ corresponds to a voter $t\in [n]$ satisfying 
$d(y_t, x_t) < d(y_{t \oplus 1}, x_t) < \cdots < d(y_{t \oplus (n-1)}, x_t)$. 

\vspace{2ex}
\textbf{Claim 1:} $T_{\mathbf{s}} \setminus \{t\} = \emptyset$.

Suppose, for contradiction, that there exists another essential voter $a\in T_{\mathbf{s}} \setminus \{t\}$. 
Using the definitions of $T_{\mathbf{s}}$ and Nash equilibrium, voter $a$ has some deviation $s'_a$ such that 
$d(y_{t\oplus (n-1)}, x_a) = d(\mathcal{M}(s'_a, \mathbf{s}_{-a}), x_a) \geq d(\mathcal{M}(\mathbf{s}), x_a) = d(y_t, x_a)$. 
However, by Eq. (\ref{eq1}) and $a \neq t$, we have 
$d(y_{t \oplus (n-1)}, x_a) < d(y_t, x_a)$, 
which leads to a contradiction. 
Thus, no voter $a\neq t$ belongs to the essential set $T_{\mathbf{s}}$.

This Claim implies that $|T_{\mathbf{s}}| \leq 1$ for any equilibrium $\mathbf{s}$ of $\mathcal{M}$ under $\mathbf{x}$. 
We then establish the lower bound of $\mbox{PoA}(\mathcal{M})$ by considering two cases, depending on whether $T_{\mathbf{s}}$ is empty.

\paragraph{Case 1.} 
If $T_\mathbf{s} = \{t\}$,
there exists an unique essential voter $t$. 
Consider an instance $\mathbf{z} = (z_i)_{i\in[n]}$ where $z_t$ lies on the line segment of $y_t$ and $y_{t \oplus (n-1)}$ satisfying $d(z_t, y_t) = d(z_t, y_{t \oplus (n-1)}) - \varepsilon$, and $\varepsilon > 0$ is a sufficiently small constant. For any other voter $i\neq t$, we denote $z_i = y_{t \oplus (n-1)}$. 

Now we show that $\mathbf{s}$  also constitutes a Nash equilibrium of $\mathcal{M}$ under $\mathbf{z}$. 
Consider the essential voter $t$ and any deviation $s'_t$.
If the deviation $s'_t$ yields $\mathcal{M}(s'_t, \mathbf{s}_{-t}) \neq y_{t \oplus (n-1)}$, we have
$d(\mathcal{M}(s'_t, \mathbf{s}_{-t}), y_{t \oplus (n-1)}) \geq \min_{y\neq y'}\{y, y'\} = d (y_t, y_{t \oplus (n-1)})$. 
Combining with the triangle inequality, 
\begin{align*}
 d(\mathcal{M}(\mathbf{s}), z_t) &= d(y_t, y_{t \oplus (n-1)}) - d(z_t, y_{t \oplus (n-1)})\\
 & \leq d(\mathcal{M}(s'_t, \mathbf{s}_{-t}), y_{t \oplus (n-1)}) - d(z_t, y_{t\oplus (n-1)})  \\
 & \leq d(\mathcal{M}(s'_t, \mathbf{s}_{-t}), z_t). 
\end{align*}
 Otherwise if the deviation $s'_t$ yields $\mathcal{M}(s'_t, \mathbf{s}_{-t}) = y_{t \oplus (n-1)}$, then
$d(y_{t \oplus (n-1)}, z_t) = d(y_t, z_t) + \varepsilon > d(y_t, z_t)$ by the definition of $z_t$. 
Thus, voter $t$ cannot benefit by her deviation from $\mathbf{s}$ under $\mathbf{z}$, i.e., 
$d(\mathcal{M}(s'_t, \mathbf{s}_{-t}), z_t) \geq d(\mathcal{M}(\mathbf{s}), z_t)$ for all $s'_t$.

Then, consider any other voter $i\neq t$ with her deviation $s'_i$.
Since $i\notin T_{\mathbf{s}}$, by Eq. (2), 
we have
$\mathcal{M}(s'_i, \mathbf{s}_{-i}) \neq y_{t\oplus(n-1)}$ for all $s'_i$. 
Using the definition of candidate locations, 
$d(\mathcal{M}(s'_i, \mathbf{s}_{-i}), z_i) = d(\mathcal{M}(s'_i, \mathbf{s}_{-i}), y_{t\oplus(n-1)}) \geq d(y_t, y_{t\oplus(n-1)}) = d(\mathcal{M}(\mathbf{s}), z_i)$. 
It implies that any voter $i\neq t$ cannot benefit from any unilateral deviation. 
Thus, $\mathbf{s}$ is also a Nash equilibrium under $\mathbf{z}$ when $T_{\mathbf{s}} = \{t\}$. 

The remainder of this case demonstrates the lower bound of $\mbox{PoA}(\mathcal{M})$ via the worst instance $\mathbf{z}$. 
Notice that 
$\mbox{OPT}(\mathbf{z}) \leq d(y_{t\oplus (n-1)}, z_t)$ by selecting candidate $y_{t\oplus (n-1)}$. 
However, $SC(\mathcal{M}(\mathbf{s}), \mathbf{z}) = \sum_{i\in [n]} d(y_t, z_i) = d(y_t, z_t) + (n-1)\cdot d(y_t, y_{t\oplus (n-1)}) = (2n-1)\cdot d(y_{t\oplus (n-1)}, z_t) - n\varepsilon$. 
Thus, 
\begin{align*}
\mbox{PoA} (\mathcal{M}) & \geq \frac{SC(\mathcal{M}(\mathbf{s}), \mathbf{z}) }{\mbox{OPT} (\mathbf{z})} 
= 2n-1
   - \frac{n\varepsilon}{d(y_{t\oplus (n-1)}, z_t)}.
\end{align*}
When $\varepsilon \rightarrow 0$ tends to zero,  
$\mbox{PoA} (\mathcal{M})$ is at least $2n-1$.

\paragraph{Case 2.}
If $T_{\mathbf{s}} = \emptyset$, then there is no essential voter, i.e., $\mathcal{M}(s'_i, \mathbf{s}_{-i}) \neq y_{t\oplus(n-1)}$ for any $i$ and $s'_i$. 
Consider another instance $\mathbf{z}' = (z'_i)_{i\in[n]}$ where each $z'_i = y_{t\oplus(n-1)}$. 
For any voter $i$ and her deviation $s'_i$, 
$d(\mathcal{M}(s'_i, \mathbf{s}_{-i}), z'_i) = d(\mathcal{M}(s'_i, \mathbf{s}_{-i}), y_{t\oplus(n-1)}) \geq d(y_t, y_{t\oplus(n-1)}) = d(\mathcal{M}(\mathbf{s}), z'_i)$ since $i\notin T_{\mathbf{s}}$ and $d(y_{t}, y_{t\oplus(n-1)}) = \min_{y\neq y'}d(y,y')$.
Thus, $\mathbf{s}$ is also a Nash equilibrium under $\mathbf{z}'$.
By the construction of $\mathbf{z}'$,  
$SC(\mathcal{M}(\mathbf{s}), \mathbf{z}') = n\cdot d(y_t, y_{t\oplus (n-1)}) > 0$. 
However, $\mbox{OPT}(\mathbf{z}') = 0$ by selecting candidate $y_{t\oplus (n-1)}$. 
Thus, $\mbox{PoA}(\mathcal{M}) = +\infty > 2n -1$. 

Summing up, $\mbox{PoA}(\mathcal{M})$ is at least $2n -1$ on $n$ voters. 
\qed
\end{proof}

From Theorem \ref{th1},  no voting mechanism can achieve a PoA strictly less than $2n-1$. 
On a positive note,  Lemma \ref{lemma2} provides  key insights for designing unanimous mechanisms. 
Then, we explore the Dictatorship (see Mechanism \ref{mech2}),  which  returns the dictator's report and  ignores all others. 

\begin{algorithm}
    \caption{Dictatorship}
    \label{mech2}
    \textbf{Input}: $C = \{y_1, \ldots, y_m\}$, $V =[n]$, and $\mathbf{s} = (s_1, \ldots, s_n)$  \\
    \textbf{Parameter}: let $d\in V$ denote the dictatorship voter \\
    \textbf{Output}: the outcome $\mathcal{M}_{\rm D}(\mathbf{s})$
    \begin{algorithmic}[1] %[1] enables line numbers
        %\STATE Ordering all candidates indexed by $[m]$ arbitrarily, i.e., $C =\{y_1, \ldots, y_m\}$
        %\STATE Let $d\in V$ be a dictatorial voter. 
        \STATE Let $s_d$ be the strategy of the dictatorial voter $d$ in $\mathbf{s}$. 
        \STATE  Choose the winning candidate $\mathcal{M}_{\rm D}(\mathbf{s}) = s_d$. 
    \end{algorithmic}
\end{algorithm}

To characterize the structure of Nash equilibria, the following lemma demonstrates that the dictator reports truthfully in every Nash equilibrium.

\begin{lemma}\label{lemma3}
A strategy profile $\mathbf{s}$ is a Nash equilibrium of $\mathcal{M}_{\rm D}$ under $\mathbf{x}$ if and only if the dictator $d$ is truth-telling, i.e., her strategy $s_d$ satisfies that
$d(s_d, x_d) = \min_{y\in C} d(y, x_d)$.  
\end{lemma}

By Lemma \ref{lemma3}, for any identical  $\mathbf{x} = (y)_{i\in[n]}$ with each $x_i = y\in C$, 
every Nash equilibrium $\mathbf{s}$ of $\mathcal{M}_{\rm D}$ under $\mathbf{x}$ results in $\mathcal{M}(\mathbf{s}) = y$.
Consequently, Mechanism \ref{mech2} is unanimous, a necessary condition for a bounded PoA.

\begin{theorem}\label{th2}
 For Dictatorship mechanism $\mathcal{M}_{\rm D}$, the Price of Anarchy on $n$ voters is exactly  $2n -1$.   
\end{theorem}

\begin{proof}
Consider any instance $(C, \mathbf{x})$ with $n$ voters.
Let  $\mathbf{t} = (t_1, \ldots, t_n)$ be a truth-telling profile, where each $t_i$ is a closest candidate to $x_i$, i.e., $d(t_i, x_i) = \min_{y\in C} d(y, x_i)$.
Using Lemma~\ref{lemma3}, $\mathbf{t}$ is a Nash equilibrium of $\mathcal{M}_{\rm D}$ under $\mathbf{x}$. 
Let $\mathbf{s}$ denote any Nash equilibrium of $\mathcal{M}_{\rm D}$ under $\mathbf{x}$. 
By Mechanism~\ref{mech2}, $\mathcal{M}_{\rm D} (\mathbf{s}) = s_d$, where $d$ is the dictator. 
%Using Lemma~\ref{lemma3}, voter $d$ must be truth-telling, i.e.,
%$d (x_d, s_d) = \min_{y\in C} d(x_d, y)$. 
Let $y^* \in \arg\min_{y\in C} \sum_{i\in[n]}d(y, x_i)$ be an optimal outcome under $\mathbf{x}$. Thus,
\begin{align*}
SC(\mathcal{M}&_{\rm D}(\mathbf{s}), \mathbf{x})  = d(s_d, x_d) + \sum_{i\neq d} d(s_d, x_i) \\
& \leq d(y^*, x_d) + \sum_{i\neq d} [d(y^*, x_i) + d(y^*, x_d) + d(s_d, x_d)] \\
& \leq  \sum_{i\in [n]} d(y^*, x_i) + 2(n-1) \cdot d(y^*, x_d) \\
& \leq (2n-1)\cdot \mathrm{OPT}(\mathbf{x}), 
\end{align*}
%where the first two inequalities hold since $d(s_d, x_d) = \min_{y} d(y, x_d) \leq d(y^*, x_d)$ and the triangle inequality
%$d(s_d, x_i) \leq d(y^*, x_i) + d(y^*, x_d) +d(s_d, x_d)$; and 
%the last inequality holds by $d(y^*, x_d) \leq \sum_{i\in[n]} d(y^*, x_i) = \mathrm{OPT}(\mathbf{x})$. 
$\mathrm{PoA} (\mathcal{M}_{\rm D}) \leq 2n -1$ on $n$ voters. 
By using Theorem~\ref{th1}, $\mathrm{PoA} (\mathcal{M}_{\rm D}) = 2n -1$.
\qed
\end{proof}

From the perspective of the PoA, 
Mechanism \ref{mech2} achieves optimality among  deterministic  mechanisms, since it attains the tight lower bound of $2n-1$. 
However, it performs poorly in terms of PoS.

\begin{remark}\label{remark1}
The Price of Stability of $\mathcal{M}_{\rm D}$ is equal to $2n-1$ on $n$ voters.
\end{remark}

\subsection{Lower and Upper Bounds on the PoS}

For voting mechanisms, the PoS complements the PoA in measuring  the inefficiency of the best equilibrium.
We first show that no mechanism  can achieve a PoS below $3$, even with two candidates and two voters.

\begin{theorem}\label{th3}
For any deterministic mechanism $\mathcal{M}$, the Price of Stability of $\mathcal{M}$ is at least $3$.
\end{theorem}

\begin{proof}
Consider any instance with two candidates $C= \{y_1, y_2\}$ and two voters $V =[2]$. 
Denote by $\ell = d(y_1, y_2)$ the distance between two candidates.
Notice that there are $2^2$ possible strategy profiles, forming the set $\mathcal{S} = \{(y_1, y_1), (y_1, y_2), (y_2, y_1), (y_2, y_2)\}$. 
We show the conclusion by analyzing three cases, depending on the outcome structure of the mechanism $\mathcal{M}$. 

\paragraph{Case 1.} 
If $\mathcal{M}$ satisfies that there exists $y\in C$, s.t.,
$|\{\mathbf{s} \in \mathcal{S}: \mathcal{M}(\mathbf{s}) = y \}| = 0$. 
It means that $\mathcal{M}$ always return the same outcome $\bar{y} \neq y$ for all $4$ strategy profiles. 
Consider an instance $\mathbf{x}$ with $x_1 = x_2 = y$. 
Any strategy profile $\mathbf{s}\in \mathcal{S}$  is a Nash equilibrium of $\mathcal{M}$ under $\mathbf{x}$. 
Thus, 
$SC(\mathcal{M}(\mathbf{s}), \mathbf{x}) = 2\cdot d(\bar{y}, y) > 0$, implying that
$\inf_{\mathbf{s}\in Q_{\mathbf{x}}}SC(\mathcal{M}(\mathbf{s}), \mathbf{x}) > 0$. 
However, $\mbox{OPT}(\mathbf{x}) = 0$ by selecting candidate $y$. 
By the definition of PoS, we have
$\mbox{PoS}(\mathcal{M}) \geq \inf_{\mathbf{s}\in Q_{\mathbf{x}}}SC(\mathcal{M}(\mathbf{s}), \mathbf{x})/ \mbox{OPT}(\mathbf{x}) = + \infty$.

\paragraph{Case 2.}
If $\mathcal{M}$ satisfies that there exists $y\in C$, s.t., $|\{\mathbf{s} \in \mathcal{S}: \mathcal{M}(\mathbf{s}) = y \}| = 1$. 
Assume w.l.o.g. that $\mathcal{M}(\mathbf{a}) = y$. 
It follows that $\mathcal{M}(\mathbf{s}) = \bar{y} \neq y$ for all $\mathbf{s} \in \mathcal{S} \setminus \{\mathbf{a}\}$. 
Consider an instance $\mathbf{z}$ where both $z_i$ are on the line segment of two candidates such that
\begin{align*}
& d(z_1, y) = 1/2\cdot \ell +\varepsilon, \quad d(z_1, \bar{y}) = 1/2\cdot \ell - \varepsilon; \\
& d(z_2, y) = \varepsilon, \qquad\qquad~~~ d(z_2, \bar{y}) = \ell - \varepsilon, 
 \end{align*}
where $\varepsilon \in (0, \ell/2)$ is a sufficiently small constant. 
For voter $1$ with deviation $a'_1$, 
$d(\mathcal{M}(a'_1, \mathbf{a}_{-1}), z_1) = d(\bar{y}, z_1) = 1/2\cdot \ell - \varepsilon < 1/2\cdot \ell + \varepsilon = d(\mathcal{M}(\mathbf{a}), z_1)$. That means voter $1$ can benefit by her deviation from $\mathbf{a}$, and therefore,
$\mathbf{a}$ is not a Nash equilibrium of $\mathcal{M}$ under $\mathbf{z}$. 
Thus, any Nash equilibrium $\mathbf{s}$  lies in $\mathcal{S} \setminus \{\mathbf{a}\}$ under $\mathbf{z}$, and satisfies $\mathcal{M}(\mathbf{s}) = \bar{y}$. 
It follows that
$\inf_{\mathbf{s} \in Q_{\mathbf{z}}} SC(\mathcal{M}(\mathbf{s}), \mathbf{z}) = 3/2\cdot \ell - 2\varepsilon$. 
However, 
$\mbox{OPT}(\mathbf{z}) = 1/2\cdot \ell + 2\varepsilon$. 
Hence,  $\mbox{PoS}(\mathcal{M})$ is at least $3 - 16\varepsilon/ (\ell + 4\varepsilon)$, which tends to $3$ while $\varepsilon \rightarrow 0$.

\paragraph{Case 3.}
If $\mathcal{M}$ satisfies that there exists $y\in C$, s.t., $|\{\mathbf{s} \in \mathcal{S}: \mathcal{M}(\mathbf{s}) = y \}| = 2$. 
It implies that $|\{\mathbf{s} \in \mathcal{S}: \mathcal{M}(\mathbf{s}) = \bar{y} \}| = 2$, where $\bar{y} \neq y\in C$. 
Let  $\mathbf{a}$ and $\mathbf{b}$ be the profiles with
 $\mathcal{M}(\mathbf{a}) = \mathcal{M}(\mathbf{b}) = y$. 
Firstly, 
there must exist some voter $i$ with deviation $a'_i$ s.t. $ \mathbf{b} = (a'_i, \mathbf{a}_{-i})$. 
Otherwise, 
the instance $\mathbf{z}$ defined in Case 2 would admits no Nash equilibrium, contradicting the equilibrium property of $\mathcal{M}$. 
Thus, assume w.l.o.g. that $\mathbf{b} = (a'_1, \mathbf{a}_{-1})$.

Consider an instance $\mathbf{z}' = (z'_1, z'_2)$, where both $z'_i$ are on the line segment of two candidates such that 
\begin{align*}
& d(z'_1, \bar{y}) = \ell - \varepsilon, \qquad\quad~ d(z'_1, y) = \varepsilon; \\
& d(z'_2, \bar{y}) = 1/2\cdot \ell - \varepsilon, \quad d(z'_2, y) = 1/2\cdot \ell + \varepsilon.
\end{align*}   
Combining with the initial assumption of this case and $\mathbf{b} = (a'_1, \mathbf{a}_{-1})$,
we have 
$\mathcal{M}(a'_2, \mathbf{a}_{-2}) = \mathcal{M}(b'_2, \mathbf{b}_{-2}) = \bar{y}$.
For voter $2$, 
$d(\mathcal{M}(a'_2, \mathbf{a}_{-2}), z'_2) = d(\mathcal{M}(b'_2, \mathbf{b}_{-2}), z'_2) < d(\mathcal{M}(\mathbf{b}), z'_2) = d(\mathcal{M}(\mathbf{a}), z'_2)$, implying that voter $2$ can benefit by her deviation from $\mathbf{a}$ (or $\mathbf{b}$). 
Thus, any Nash equilibrium $\mathbf{s}$ (e.g. $\mathbf{s} = (a_1, a'_2)$) under $\mathbf{z}'$ satisfies that 
$\mathbf{s} \notin \{\mathbf{a}, \mathbf{b}\}$, and therefore $\mathcal{M}(\mathbf{s}) = y$. 
Furthermore, 
$\inf_{\mathbf{s}\in Q_{\mathbf{z}'}} SC(\mathcal{M}(\mathbf{s}), \mathbf{z}') = 3/2\cdot \ell - 2\varepsilon$ and $\mbox{OPT}(\mathbf{z}') = 1/2\cdot \ell + 2\varepsilon$. 
When the parameter $\varepsilon$ tends to zero, the lower bound of $\mbox{PoS}(\mathcal{M})$ tends to $3$. 
\qed
\end{proof}

While Mechanism \ref{mech2} has a large PoS of $2n-1$ according to Remark~\ref{remark1}, it  matches the lower bound $3$ when $n=2$ voters.  
To explore voting mechanisms with improved PoS for general $n$, 
we propose Mechanism \ref{mech3}, which executes Mechanism \ref{mech1} for $n\geq 3$  and 
Mechanism \ref{mech2} for  $n=2$.

\begin{algorithm}
    \caption{Plurality+Dictatorship}
    \label{mech3}
    \textbf{Input}:  $C = \{y_1,\ldots,y_m\}$, $V=[n]$, and $\mathbf{s} = (s_1,\ldots,s_n)$  \\
    \textbf{Output}: the outcome $\mathcal{M}_{+}(\mathbf{s})$
    \begin{algorithmic}[1] %[1] enables line numbers
        \IF{$n \geq 3$}
        \STATE Run Plurality (Mech.~\ref{mech1}), return  $\mathcal{M}_{+}(\mathbf{s}) = \mathcal{M}_{\rm S}(\mathbf{s})$;
        \ELSE
        \STATE Run Dictatorship (Mech.~\ref{mech2}), return $\mathcal{M}_{+}(\mathbf{s}) = \mathcal{M}_{\rm D}(\mathbf{s})$;
      \ENDIF
    \end{algorithmic}
\end{algorithm}

\begin{theorem}\label{th4}
For the Plurality+Dictatorship mechanism $\mathcal{M}_{+}$,  the Price of Stability of $\mathcal{M}_{+}$ is exactly  $3$.  
\end{theorem}

\begin{proof}
Consider any instance $(C, \mathbf{x})$ with $m$ candidates and $n$ voters. 
By Mechanism \ref{mech3}, there are two subprocesses for the cases of $n\geq 3$ and $n = 2$. 
If $n \geq 3$, then $\mathcal{M}_{+}(\mathbf{s}) = \mathcal{M}_{\rm S}(\mathbf{s})$. 
Let $y^*\in C$ be the optimal solution under $\mathbf{x}$.  
Consider the identical strategy profile $\mathbf{s} = (y^*)_{i\in[n]}$, 
where $s_i = y^*$ for all $i$.  
Using Mechanism \ref{mech1},
$\delta_{\mathbf{s}}(y^*) = n$, and $score_{\mathbf{s}}(y^*) = \varphi(n) > \varphi(0) = score_{\mathbf{s}}(y)$ for any other $y\neq y^*$. It implies that $\mathcal{M}_{+}(\mathbf{s}) = \mathcal{M}_{\rm S}(\mathbf{s}) = y^*$. 
For any voter $i$ with $s'_i\neq y^*$, 
$score_{(s'_i, \mathbf{s}_{-i})}(y^*) = \varphi(n-1) > \varphi(1) = score_{(s'_i,\mathbf{s}_{-i})}(s'_i)$.
Thus, $\mathcal{M}_{+}(s'_i, \mathbf{s}_{-i}) = y^* = \mathcal{M}_{+}(\mathbf{s})$, implying that $\mathbf{s}$ is a Nash equilibrium under $\mathbf{x}$. 
Thus, $\mbox{PoS}(\mathcal{M}_{+}) \leq SC(\mathcal{M}_{+}(\mathbf{s}), \mathbf{x}) / \mbox{OPT}(\mathbf{x}) = 1$ on $n \geq 3$ voters. 
Otherwise if $n = 2$, 
$\mathcal{M}_{+}(\mathbf{s}) = \mathcal{M}_{\rm D}(\mathbf{s})$ for
 any strategy profile $\mathbf{s}$. 
Using Theorem \ref{th2}, $\mbox{PoS}(\mathcal{M}_{+}) = \mbox{PoS}(\mathcal{M}_{\rm D}) \leq \mbox{PoA}(\mathcal{M}_{\rm D}) \leq 2n -1 = 3$.
Combining with Theorem \ref{th3} of $\mbox{PoS}(\mathcal{M}_{+}) \geq 3$,
$\mbox{PoS}(\mathcal{M}_{+})$ is exactly $3$ on $ n =2$ voters. 
\qed
\end{proof}

\section{Randomized Mechanisms}\label{section4}

This section investigates randomized voting mechanisms that select a probability distribution over candidates. 
We provide bounds  on both the PoA and the PoS for such mechanisms.

\subsection{Lower Bounds on the PoA and the PoS}

To show the lower bound on the PoS, we focus on instances with two candidates, i.e., $C=\{y_1, y_2\}$. 
Let $L(y_1) = \{y\in S: d(y_1, y) \leq d(y_2, y)\}$ denote the region closer to candidate $y_1$, and let $L(y_2) = \{y\in S:  d(y_2, y) < d(y_1, y)\}$ be the complementary region. 
Consider any randomized mechanism $\mathcal{M}$. 
For two-candidate instances, 
we observe a key property of Nash equilibria induced by $\mathcal{M}$.

\begin{lemma}\label{lemma4} 
For any instance $(C,\mathbf{x})$ with two candidates, let $\mathbf{s}$ denote a Nash equilibrium  of $\mathcal{M}$ under $\mathbf{x}$.  The profile $\mathbf{s}$ is also a Nash equilibrium of $\mathcal{M}$ under any $\mathbf{z}$ where each $z_i$ belongs to the same region $L(y_j)$ with $x_i$. 

\end{lemma}

Based on the above lemma, we obtain the lower bound on the PoS for all randomized voting mechanisms. 

\begin{theorem}\label{th5}
For any randomized voting mechanism $\cal{M}$, the Price of Stability of $\mathcal{M}$ is at least $2$. 
\end{theorem}

\begin{proof}
Consider any instance with two candidates and two voters, where $C=\{y_1, y_2\}$, $V=[2]$, and $d(y_1, y_2) = \ell > 0$.  
Let $\mathcal{S} = \{(y_1, y_1), (y_1,y_2), (y_2, y_1), (y_2, y_2)\}$ denote the set of all $4$ possible strategy profiles. 
Denote by $\mathcal{S}_{F}(\mathcal{M}) = \{\mathbf{s}\in \mathcal{S}: p_1(\mathbf{s}), p_2({\mathbf{s}}) \in (0,1)\}$ and 
$\mathcal{S}_{G}(\mathcal{M}) = \{\mathbf{s}\in \mathcal{S}: p_1(\mathbf{s}), p_2(\mathbf{s}) \in\{0,1\}\}$ the sets of strategy profiles yielding fractional and integral outcomes of $\mathcal{M}$ respectively. 

We show the conclusion by categorizing all mechanisms according to  their outcome structures. 
If $|\mathcal{S}_{F}(\mathcal{M})| = 0$, then
all strategy profiles yielding integral outcomes;
hence $\mathcal{M}$ is deterministic and satisfies $\mbox{PoS}(\mathcal{M}) \geq 3> 2$ by Theorem \ref{th3}. 
If $|\mathcal{S}_{F}(\mathcal{M})| \geq 3$, then there must exist some $y_j \in C$ s.t. $p_j(\mathbf{s}) < 1$ for all $\mathbf{s} \in \mathcal{S}$. 
Consider an instance $\mathbf{w}$ with $w_1 = w_2 = y_j$. 
Any Nash equilibrium $\mathbf{s}$ of $\mathcal{M}$ under $\mathbf{w}$ leads to a fractional outcome. 
Therefore, $\inf_{\mathbf{s}\in Q_{\mathbf{w}}} SC(\mathcal{M}(\mathbf{s}), \mathbf{w}) > 0$, 
implying that $\mbox{PoS}(\mathcal{M}) \geq \inf_{\mathbf{s}\in Q_{\mathbf{w}}} SC(\mathcal{M}(\mathbf{s}), \mathbf{w}) / \mbox{OPT}(\mathbf{w}) = +\infty >2$.

The following remains to consider the case $|\mathcal{S}_{F}(\mathcal{M})| \in\{1,2\}$.  Note that it implies $|\mathcal{S}_{G}(\mathcal{M})| \in \{2,3\}$. 
If there exists some $y_j\in C$ satisfying $p_j(\mathbf{s}) = 1$ for all $\mathbf{s} \in \mathcal{S}_{G}(\mathcal{M})$. 
We can obtain $\mbox{PoS}(\mathcal{M}) = +\infty > 2$ by constructing a similar instance to the above $\mathbf{w}$.
Therefore, we assume that there exist $\mathbf{a}, \mathbf{b} \in \mathcal{S}_{G}(\mathcal{M})$ s.t. $p_1(\mathbf{a}) = 1$ and $p_2(\mathbf{b}) = 1$.  
Consider an instance $\mathbf{x} = (x_1, x_2)$, where 
$x_1 = y_1 \in L(y_1)$, $x_2 \in L(y_2)$ satisfies $d(y_1, x_2) = 1/2 \cdot \ell + \varepsilon$, $d(y_2, x_2) = 1/2 \cdot\ell - \varepsilon$. 
Notice that the optimal solution is $y_1$ under $\mathbf{x}$, yielding that $\mbox{OPT}(\mathbf{x}) = 1/2 \cdot \ell + \varepsilon$. 
The proof proceeds by  analyzing two cases depending on Nash equilibrium solutions under $\mathbf{x}$.

\paragraph{Case 1.}
If there exists a Nash equilibrium $\mathbf{s}$ of $\mathcal{M}$ under $\mathbf{x}$ satisfying $p_1(\mathbf{s}) = 1$. 
By Definition \ref{ne}, voter $2$ cannot benefit by her deviation $s'_2 \neq s_2$, i.e., 
$1/2\cdot\ell + \varepsilon = cost_{x_2}(\mathcal{M}, \mathbf{s}) \leq cost_{x_2}(\mathcal{M},(s'_2, \mathbf{s}_{-2})) = 1/2\cdot \ell + (2\cdot p_1(s'_2, \mathbf{s}_{-2}) - 1) \cdot \varepsilon$, implying that $p_1(s'_2, \mathbf{s}_{-2}) = 1$. Therefore,  both strategy profiles $\mathbf{s}$ and $(s'_2, \mathbf{s}_{-2})$ fall in $\mathcal{S}_{G}(\mathcal{M})$. Since $p_2(\mathbf{s}) = p_2(s'_2, \mathbf{s}_{-2}) = 0 \neq 1 = p_2(\mathbf{b})$, we have $\mathcal{S}_{G}(\mathcal{M}) = \{\mathbf{s}, (s'_2, \mathbf{s}_{-2}), \mathbf{b}\}$ and $|\mathcal{S}_{F}(\mathcal{M})| = 1$.

Consider another instance $\mathbf{z}$, where $z_1 = y_2 \in L(y_2)$ and $z_2\in L(y_1)$ satisfy that $d(y_1, z_2)= 1/2\cdot \ell - \varepsilon$ and $d(y_2, z_2)= 1/2\cdot \ell + \varepsilon$.  
By Definition \ref{ne}, 
no strategy profile $\mathbf{s}$ in $\mathcal{S}_{G}(\mathcal{M})$ is  a Nash equilibrium under $\mathbf{z}$. 
Thus, $\mathbf{z}$ admits a unique Nash equilibrium $\mathbf{c}$, and $\mathcal{S}_{F}(\mathcal{M}) = \{\mathbf{c}\}$. 
Furthermore, $SC(\mathcal{M}(\mathbf{c}), \mathbf{z}) = p_1(\mathbf{c})\cdot (3/2\cdot \ell - \varepsilon) + p_2(\mathbf{c})\cdot (1/2\cdot \ell + \varepsilon)$, and $\mbox{OPT}(\mathbf{z}) = 1/2\cdot \ell + \varepsilon$. 
When  $\varepsilon$ tends to zero, $\mbox{PoS}(\mathcal{M}) \geq \inf_{\mathbf{s}\in Q_{\mathbf{z}}} SC(\mathcal{M}(\mathbf{s}), \mathbf{z})/ \mbox{OPT}(\mathbf{z})  \geq 1 + 2\cdot p_1(\mathbf{c})$. 

Consider an instance $\mathbf{z}'$, where $z'_1 \in L(y_2)$ satisfies that $d(y_1, z'_1) = 1/2\cdot \ell + \varepsilon$ and $d(y_2, z'_1) = 1/2 \cdot \ell - \varepsilon$, and $z'_2 = y_1 \in L(y_1)$. Based on Lemma \ref{lemma4}, $\mathbf{c}$ is also the unique Nash equilibrium under $\mathbf{z}'$. 
Thus, $SC(\mathcal{M}(\mathbf{c}), \mathbf{z}') = p_1(\mathbf{c})\cdot (1/2\cdot \ell + \varepsilon) + p_2(\mathbf{c})\cdot (3/2\cdot \ell - \varepsilon)$, and $\mbox{OPT}(\mathbf{z}') = 1/2\cdot \ell + \varepsilon$. 
When $\varepsilon \rightarrow 0$, $\mbox{PoS}(\mathcal{M}) \geq 3 - 2\cdot p_1(\mathbf{c})$. 
To sum up, we obtain a lower bound of $\mbox{PoS}(\mathcal{M})$ which suffices that 
\begin{equation}\label{eq4}
\mbox{PoS} (\mathcal{M}) \geq \beta = \max \left\{ 1 + 2 \cdot p_1 (\mathbf{c}), \quad 3 - 2\cdot p_1(\mathbf{c}) \right\}. 
\end{equation}
Notice that the bound $\beta$ achieves the minimum value when  
$1 + 2 \cdot p_1 (\mathbf{c}) = 3 - 2\cdot p_1(\mathbf{c})$. 
Thus, $\beta \geq 2$ where the equality holds if $p_1(\mathbf{c}) = 1/2$. 
By Eq. (\ref{eq4}), $\mbox{PoS}(\mathcal{M}) \geq 2$ in this case.

\paragraph{Case 2.} If any Nash equilibrium $\mathbf{s}$ under $\mathbf{x}$ satisfies $p_1(\mathbf{s})\in[0,1)$. 
Then $\mathbf{s} \neq \mathbf{a}$, since $p_1(\mathbf{a}) = 1$.  
If there exists a Nash equilibrium $\mathbf{s} \in \mathcal{S}_{G}(\mathcal{M})$ satisfying $p_2(\mathbf{s}) = 1$,  by Definition \ref{ne}, we have $p_2(s'_1, \mathbf{s}_{-1}) = 1$. 
This implies that $\mathcal{S}_{G}(\mathcal{M}) = \{\mathbf{a}, \mathbf{s}, (s'_1, \mathbf{s}_{-1})\}$ and $|\mathcal{S}_{F}(\mathcal{M})| = 1$, which leads to $\mbox{PoS}(\mathcal{M}) \geq 2$ by an analysis symmetric to Case 1.

Henceforth, assume that any Nash equilibrium $\mathbf{s}$ under $\mathbf{x}$ satisfying $p_1(\mathbf{s})\in(0,1)$. 
Note that there are at most 
two strategy profiles $\mathbf{c}, \mathbf{d} \in \mathcal{S}_F(\mathcal{M})$ such that $p_1(\mathbf{c}), p_1(\mathbf{d}) \in (0,1)$. 
It is impossible that both $\mathbf{c}$ and $\mathbf{d}$ constitute Nash equilibria under $\mathbf{x}$;
otherwise, no Nash equilibrium would exist for  instance $\mathbf{z}$  defined in Case 1, 
contradicting the assumption of $\mathcal{M}$.
Thus, there exists at most one Nash equilibrium $\mathbf{d}\in\mathcal{S}_{F}(\mathcal{M})$ under $\mathbf{x}$. 
Furthermore, 
$\inf_{\mathbf{s}\in Q_{\mathbf{x}}}SC(\mathcal{M}(\mathbf{s}), \mathbf{x}) \geq SC(\mathcal{M}(\mathbf{d}), \mathbf{x})
\geq p_1(\mathbf{d})\cdot (1/2 \cdot \ell + \varepsilon) + p_2(\mathbf{d})\cdot (3/2\cdot \ell - \varepsilon)$. 
However, the optimal cost is $\mbox{OPT}(\mathbf{x}) = 1/2\cdot \ell + \varepsilon$, implying that $\mbox{PoS}(\mathcal{M}) \geq 3 - 2\cdot p_1(\mathbf{d})$
when $\varepsilon$ tends to zero.

Consider another instance $\mathbf{x}'$, where $x'_1 \in L(y_1)$ satisfies that $d(y_1, x'_1) = 1/2\cdot \ell - \varepsilon$ and $d(y_2, x'_1) = 1/2\cdot \ell + \varepsilon$, and $x'_2 = y_2 \in L(y_2)$. 
Notice that each $x'_i$ belongs to the same $L(y_j)$ with $x_i$. 
Using Lemma \ref{lemma4}, 
there exists at most one Nash equilibrium $\mathbf{d} \in \mathcal{S}_{F}(\mathcal{M})$ under $\mathbf{x}'$.
Thus, 
$\inf_{\mathbf{s}\in Q_{\mathbf{x}'}}SC(\mathcal{M}(\mathbf{s}), \mathbf{x}') \geq p_1(\mathbf{d})\cdot (3/2\cdot \ell - \varepsilon) + p_2(\mathbf{d}) \cdot (1/2\cdot \ell + \varepsilon)$, 
and $\mbox{OPT}(\mathbf{x}') = 1/2\cdot \ell + \varepsilon$. 
When the value of $\varepsilon$ tends to zero, 
$\mbox{PoS}(\mathcal{M}) \geq 1 + 2\cdot p_1(\mathbf{d})$. 

Summing up, the lower bound of $\mbox{PoS}(\mathcal{M})$ satisfies that 
$\mbox{PoS}(\mathcal{M}) \geq \max\{ 1 + 2\cdot p_1(\mathbf{d}), 3 - p_1(\mathbf{d}) \} \geq 2$. 
\qed
\end{proof}

Based on definitions of the PoA and the PoS, $\mbox{PoA}(\mathcal{M}) \geq \mbox{PoS}(\mathcal{M})$. 
Combining with the above theorem, we obtain a general lower bound of $2$ on the PoA. 

\begin{corollary}\label{cor1}
For any randomized voting mechanism $\mathcal{M}$, the Price of Anarchy of $\mathcal{M}$ is at least $2$.
\end{corollary}

\subsection{Upper Bounds on the PoA and the PoS}

For the special setting of two candidates (i.e., $C =\{y_1, y_2\}$), we first explore the Piecewise mechanism (see Mechanism~\ref{mech4}), which is introduced by Feldman et al. \cite{feldman2016voting}. 
Under this mechanism, the truth-telling profile constitutes a Nash equilibrium. 

\begin{algorithm}
    \caption{Piecewise (on $2$ candidates)}
    \label{mech4}
    \textbf{Input}: $C = \{y_1, y_2\}$, $V = [n]$, and $\mathbf{s} = (s_1, \ldots, s_n)$  \\
    \textbf{Output}: the distribution $\mathcal{M}_{\rm P}(\mathbf{s})$
    \begin{algorithmic}[1] %[1] enables line numbers       
        \STATE Compute $\delta_{\mathbf{s}}(y_1) = |\{i\in V: s_i = y_1\}|$ for candidate $y_1$. 
        \IF{$\delta_{\mathbf{s}}(y_1) \leq n/2$}
        \STATE Choose $y_{1}$ with probability $p_1(\mathbf{s}) = \frac{\delta_{\mathbf{s}}(y_1)}{2n - 2\delta_{\mathbf{s}}(y_1)}$, and choose $y_2$ w.p. $p_2(\mathbf{s}) = 1-p_1(\mathbf{s})$;
        \ELSE
        \STATE Choose $y_1$ with probability $p_1(\mathbf{s}) = \frac{3\delta_{\mathbf{s}}(y_1) - n}{2\delta_{\mathbf{s}}(y_1)}$, and choose $y_2$ w.p. $p_2(\mathbf{s}) = 1-p_1(\mathbf{s})$; 
      \ENDIF
    \end{algorithmic}
\end{algorithm}

\begin{lemma}\label{lemma5}
A strategy profile $\mathbf{s}$ is a Nash equilibrium of $\mathcal{M}_{\rm P}$ under $\mathbf{x}$ if and only if $\mathbf{s}$ is a truth-telling profile, i.e., each $s_i$ satisfies $d(s_i, x_i) = \min_{j\in[2]} d(y_j, x_i)$. 
\end{lemma}

Based on Lemma~\ref{lemma5}, we obtain an upper bound on the PoA via the Piecewise Mechanism.

\begin{theorem}\label{th6}
The Piecewise mechanism $\mathcal{M}_{\rm P}$ is a voting mechanism on $2$ candidates and the Price of Anarchy of $\mathcal{M}_{\rm P}$  is exactly $2$. 
\end{theorem}

\begin{proof}
Consider an instance $(C, \mathbf{x})$ with $\mathbf{x} = (x_i)_{i\in[n]}$. 
By Lemma \ref{lemma5}, the truth-telling strategy profile $\mathbf{t}$ is a Nash equilibrium of $\mathcal{M}_{\rm P}$ under $\mathbf{x}$, implying that $\mathcal{M}_{\rm P}$ is a voting mechanism. 
Let $\mathbf{s}$ denote any Nash equilibrium of $\mathcal{M}_{\rm P}$ under $\mathbf{x}$. 
Assume w.l.o.g. that $\delta_\mathbf{s} (y_1) \geq \delta_\mathbf{s} (y_2)$. It follows that $\delta_{\mathbf{s}} (y_1) \geq n/2$. 
Using Lines 4-5 of Mechanism \ref{mech4}, 
$p_1(\mathbf{s}) = (3\delta_{\mathbf{s}}(y_1) - n)/ (2\delta_{\mathbf{s}}(y_1))$,
$p_2(\mathbf{s}) = \delta_{\mathbf{s}}(y_2) / (2n - 2\delta_{\mathbf{s}}(y_2))$.
Let $y^*\in C$ be the optimal candidate under $\mathbf{x}$.

\paragraph{Case 1.} 
If $y^* = y_1$, then $\mbox{OPT}(\mathbf{x})\geq \sum_{x_i\in L(y_2)} d(y_1, x_i)$. 
Using the triangle inequality of $d(\cdot, \cdot)$, for any $x_i\in L(y_1)$:
$d(y_2, x_i) \leq d(y_1, x_i) + d(y_1, y_2)$;
for any $x_i \in L(y_2)$:
$d(y_2, x_i) \geq d(y_1, y_2) - d(y_1, x_i)$ which implies $d(y_1, x_i)  \geq 1/2\cdot d(y_1, y_2)$. 
By Lemma \ref{lemma5}, $|\{i\in [n]: x_i \in L(y_2)\}| = \delta_{\mathbf{s}}(y_2)$. 
Thus, $\mbox{OPT}(\mathbf{x}) \geq \sum_{x_i\in L(y_2)} d(y^*,x_i)  \geq  1/2\cdot \delta_{\mathbf{s}}(y_2)\cdot d(y_1, y_2)$.
Furthermore,
\begin{align*}
SC&(\mathcal{M}_{\rm P}(\mathbf{s}), \mathbf{x}) =
 p_1(\mathbf{s})\cdot\sum_{i\in V} d(y^*, x_i) + p_2(\mathbf{s}) \cdot \sum_{i\in V} d(y_2, x_i) \\
& \leq p_1(\mathbf{s}) \mbox{OPT}(\mathbf{x}) + p_2(\mathbf{s}) \left(\sum_{i\in V} d(y_1, x_i) + \delta_{\mathbf{s}}(y_1)\cdot d(y_1, y_2)\right) \\
& \leq \mbox{OPT}(\mathbf{x}) + \frac{\delta_{\mathbf{s}}(y_2)}{2n - 2\delta_{\mathbf{s}}(y_2)}\cdot (n - \delta_{\mathbf{s}}(y_2))\cdot d(y_1, y_2) \\
& \leq 2\cdot \mbox{OPT}(\mathbf{x}), 
\end{align*}
where the first inequality holds since the voter set $V = \{i\in V: x_i \in L(y_1)\} \cup \{i\in V: x_i\in L(y_2) \}$,  
the second and last inequalities hold by Mechanism \ref{mech4}
and $\mbox{OPT} (\mathbf{x}) \geq 1/2\cdot \delta_{\mathbf{s}}(y_2)\cdot d(y_1, y_2)$.

\paragraph{Case 2.}
If $y^* = y_2$, then $\mbox{OPT}(\mathbf{x})\geq \sum_{x_i\in L(y_1)} d(y_2, x_i)$. 
Combining with the triangle inequality, 
$\sum_{i\in [n]} d(y_1, x_i) \leq \sum_{i\in [n]} d(y_2, x_i) + \delta_{\mathbf{s}}(y_2)\cdot d(y_1, y_2)$
and $\mbox{OPT}(\mathbf{x})\geq 1/2\cdot \delta_{\mathbf{s}}(y_1) \cdot d(y_1, y_2)$.
Thus, 
\begin{small}
\begin{align*}
SC(\mathcal{M}&_{\rm P}(\mathbf{s}), \mathbf{x}) \\
%&= p_1(\mathbf{s})\cdot \sum_{i\in[n]} d(y_1, x_i) + p_2(\mathbf{s})\cdot \mbox{OPT}(\mathbf{x}) \\
&\leq p_1(\mathbf{s})\left( \mbox{OPT}(\mathbf{x}) + \delta_{\mathbf{s}}(y_2) \cdot d(y_1, y_2) \right) + p_2(\mathbf{s}) \cdot \mbox{OPT}(\mathbf{x}) \\
& \leq \mbox{OPT}(\mathbf{x}) \cdot \left( 1 + 2\cdot\frac{3\delta_{\mathbf{s}}(y_1) - n}{2\delta_{\mathbf{s}}(y_1)} \cdot \frac{n - \delta_{\mathbf{s}}(y_1)}{\delta_{\mathbf{s}}(y_1)} \right) \\
& \leq 2\cdot \mbox{OPT}(\mathbf{x}).
\end{align*}
\end{small}
%where the last inequality holds since $(3\delta_{\mathbf{s}}(y_1) - n)\cdot (n - \delta_{\mathbf{s}}(y_1))/ \delta_{\mathbf{s}}^2(y_1)$ achieves the maximum value when $\delta_{\mathbf{s}}(y_1) = n/2$.

Hence, $\mbox{PoA}(\mathcal{M}_{\rm P}) \leq 2$.
Using Theorem \ref{th5}, $\mbox{PoA}(\mathcal{M}) \geq 2$ for any randomized $\mathcal{M}$. 
Thus, $\mbox{PoA}(\mathcal{M}_{\rm P})$ is exactly $2$.
\end{proof}

By combining Theorems~\ref{th5} and ~\ref{th6}, we conclude that the Piecewise mechanism achieves PoA optimality for the two-candidate case. 
Moving to the general setting, we explore the Randomized-Dictatorship mechanism (see Mechanism~\ref{mech5}, \cite{feldman2016voting}) to analyze the upper bound of the PoA.

\begin{algorithm}
    \caption{Randomized-Dictatorship}
    \label{mech5}
    \textbf{Input}: $C = \{y_1, \ldots, y_m\}$, $V = [n]$, and  $\mathbf{s} = (s_1, \ldots, s_n)$  \\
    \textbf{Output}: the distribution $\mathcal{M}_{\rm R}(\mathbf{s})$
    \begin{algorithmic}[1] %[1] enables line numbers
        %\STATE Ordering all candidates indexed by $[m]$ arbitrarily, i.e., $C =\{y_1, \ldots, y_m\}$
        %\STATE Let $d\in V$ be a dictatorial voter. 
        \FOR{each $y_j\in C$}
        \STATE  Compute $\delta_{\mathbf{s}}(y_j) = |\{i\in V: s_i = y_j\}|$;
        \ENDFOR
        \STATE Choose $y_j$ with probability $p_{j}(\mathbf{s}) = \frac{\delta_{\mathbf{s}}(y_j)}{n}$ for each $j\in[m]$. 
    \end{algorithmic}
\end{algorithm}

\begin{theorem}\label{th7}
For  Randomized-Dictatorship mechanism $\mathcal{M}_{\rm R}$, the Price of Anarchy of $\mathcal{M}_{\rm R}$ is equal to $3 - 2/n$ on $n$ voters.  
\end{theorem}

\begin{proof}
Let $\mathbf{a} = (a_1, \ldots, a_n)$ be any strategy profile. 
%Under the distribution $\mathcal{M}_{\rm R}(\mathbf{a})$, each voter $i$'s cost is calculate by 
%$cost_{x_i} (\mathcal{M}_{\rm R}, \mathbf{a}) = \sum_{j\in[m]} \delta_{\mathbf{a}}(y_j) / n \cdot d(y_j, x_i) = \sum_{k\in[n]} 1/n\cdot d(a_k, x_i)$.
%For any voter $i$ and her deviation $a'_i$, 
%$cost_{x_i}(\mathcal{M}_{\rm R}, (a'_i, \mathbf{a}_{-i})) - cost_{x_i}(\mathcal{M}_{\rm R}, \mathbf{a}) = 1/n\cdot(d(a'_i, x_i) - d(a_i, x_i))$.
We can verify that $\mathbf{a}$ is a Nash equilibrium of $\mathcal{M}_{\rm R}$ under $\mathbf{x}$ if and only if $\mathbf{a}$ is truth-telling, i.e., each $a_i$ satisfies 
$d(a_i, x_i) = \min_{y\in C} d(y, x_i)$. 
By the similar analysis of  Feldman et al.~\cite{feldman2016voting}, 
%To demonstrate the upper bound of $\mbox{PoA}(\mathcal{M}_{\rm R})$, let $\mathbf{s}$ and $y^*$  be any Nash equilibrium and the optimal solution under $\mathbf{x}$ respectively. 
%By the triangle inequaliAAIMty of $d(\cdot, \cdot)$, we have
%$SC(\mathcal{M}_{\rm R}(\mathbf{s}),\mathbf{x}) 
%\leq 1/n\cdot \mbox{OPT}(\mathbf{x}) + 1/n \sum_{i\in[n]} \sum_{k \neq i} (d(y^*, s_k) + d(y^*,x_i))
%\leq \mbox{OPT}(\mathbf{x}) + 1/n\cdot \sum_{i\in [n]}\sum_{k\neq i} (d(s_k, x_k) + d(y^*, x_k))$. 
%Since any Nash equilibrium $\mathbf{s}$ is truth-telling,
%$d(s_k, x_k) \leq d(y^*, x_k)$ for any voter $k$. 
%Thus, 
%$SC(\mathcal{M}_{\rm R}(\mathbf{s}), \mathbf{x}) \leq \mbox{OPT}(\mathbf{x}) + 2/n\cdot \sum_{i\in [n]}\sum_{k\neq i} d(y^*, x_k)) = (3 - 2/n) \cdot \mbox{OPT}(\mathbf{x})$. 
we can obtain $\mbox{PoA}(\mathcal{M}_{\rm R}) \leq 3 -2/n$.

The following illustrates the lower bound of $\mbox{PoA}(\mathcal{M}_{\rm R})$. 
Consider an instance $(C, \mathbf{z})$ where $C = \{y_1, y_2, y_3\}$ and $\mathbf{z} = (z_1, \ldots, z_n)$. 
All three candidates are located on the line with $d(y_1, y_2) = d(y_2, y_3) = \ell = 1/2\cdot d(y_1, y_3)$. 
For voters $1$ and $n$, their locations are defined as: 
\begin{small}
\begin{align*}
& d(y_1, x_1) = \ell/2 - \varepsilon,~ d(y_2, x_1) = \ell/2 + \varepsilon,~ d(y_3, x_1) = 3\ell/2 + \varepsilon;\\
& d(y_1, x_n) = 3\ell/2 + \varepsilon,~ d(y_2, x_n) = \ell/2 + \varepsilon,~ d(y_3, x_n) = \ell/2 - \varepsilon.
\end{align*}
\end{small}
For any other $i\neq \{1,n\}$, define $x_i = y_2$. 
By the above analysis, any Nash equilibrium of $\mathcal{M}_{\rm R}$ under $\mathbf{z}$ is truth-telling, i.e., 
 $s_1 = y_1$, $s_n = y_3$, and $s_i = y_2$ for any other $i\neq \{1,n\}$. 
Thus, 
$SC(\mathcal{M}_{\rm R}(\mathbf{s}), \mathbf{x}) = \sum_{i\in [n]} cost_{z_i}(\mathcal{M}_{\rm R}, \mathbf{s}) = (3-2n)\cdot(\ell + 2\varepsilon) -4\varepsilon$. 
However, $\mbox{OPT}(\mathbf{z}) = \ell + 2\varepsilon$, implying that $SC(\mathcal{M}_{\rm R}, \mathbf{s}) / \mbox{OPT}(\mathbf{x}) \geq 3 - 2/n - 4\varepsilon/(\ell + 2\varepsilon)$. 
Thus, $\mbox{PoA}(\mathcal{M}_{\rm R}) \geq 3 -2/n$ when $\varepsilon \rightarrow 0$. 
\end{proof}

Finally, we address the tight bound on the PoS. 
The Plurality\&RanDictatorship mechanism (see Mechanism~\ref{mech6}) is proposed by combining of Mechanisms~\ref{mech1} and~\ref{mech5}. 
For $n\geq 3$, $\mbox{PoS}(\mathcal{M}_{\&}) \leq 1$ by Theorem~\ref{th4}. In the remaining case where $n=2$,  
Theorem~\ref{th7} shows that $\mbox{PoS}(\mathcal{M}_{\&}) \leq 2$. 
Hence, we obtain a tight PoS bound  by Theorem~\ref{th5}. 

\begin{algorithm}
    \caption{Plurality\&RanDictatorship}
    \label{mech6}
    \textbf{Input}: $C = \{y_1, \ldots, y_m\}$, $V = [n]$, and  $\mathbf{s} = (s_1, \ldots, s_n)$  \\
    \textbf{Output}: the distribution $\mathcal{M}_{\&}(\mathbf{s})$
    \begin{algorithmic}[1] %[1] enables line numbers
        \IF{$n \geq 3$}
        \STATE Run Plurality (Mechanism \ref{mech1}) and return $y_{\max}$;
        \STATE Choose $y_{\max}$ with probability $1$;
        \ELSE
        \STATE Run Randomized-Dictatorship (Mechanism \ref{mech5}); 
        \STATE Choose $y_{j}$ with probability $p_j(\mathbf{s}) = \frac{\delta_{\mathbf{s}}(y_j)}{n}$ for each $j\in[m]$;
        \ENDIF
    \end{algorithmic}
\end{algorithm}

\begin{theorem}\label{th8}
For Plurality\&RanDictorial Mechanism $\mathcal{M}_{\&}$, the Price of Stability of $\mathcal{M}_{\&}$  is exactly  $2$. 
\end{theorem}

\section{Conclusion and Future Work}

In this work, we studied voting mechanisms in a general metric space where ballots are restricted to a single candidate. 
Despite establishing significant negative results for deterministic and randomized mechanisms, we provided several bounds on the PoA and the PoS. 

There are several interesting directions for future work extending our framework. 
For instance, it would be valuable to explore the existence of voting mechanisms in the multi-winner settings or under 
Bayesian constraints, and to analyze their corresponding PoA and PoS bounds. 
In addition,
 Theorem~\ref{th7} and Corollary~\ref{cor1} leave an open question of  closing the gap between the PoA bound of $2$ and the upper bound of $3-2/n$ for randomized voting mechanisms.

%
% the environments 'definition', 'lemma', 'proposition', 'corollary',
% 'remark', and 'example' are defined in the LLNCS documentclass as well.
%

\begin{credits}
\subsubsection{\ackname} This work was supported in part by the National Natural Science Foundation of China (Nos. 12301418, 12301415, 12171444), and the Natural Science Foundation of Shandong Province (Nos. ZR2023QA011, ZR2022QA014).

\subsubsection{\discintname}
%It is now necessary to declare any competing interests or to specifically
%state that the authors have no competing interests. Please place the
%statement with a bold run-in heading in small font size beneath the
%(optional) acknowledgments\footnote{If EquinOCS, our proceedings submission
%system, is used, then the disclaimer can be provided directly in the system.},
The authors have no competing interests.
%to declare that are
%relevant to the content of this article. 
%Or: Author A has received research
%grants from Company W. Author B has received a speaker honorarium from
%Company X and owns stock in Company Y. Author C is a member of committee Z.
\end{credits}
\bibliographystyle{splncs04}
 \bibliography{mybibliography}

@inproceedings{zwicker2016introduction,
  title={Introduction to the theory of voting},
  author={Zwicker, William S.},
  booktitle={Handbook of Computational Social Choice},
  year={2016}
}

@book{armstrong2020analyzing,
  title={Analyzing spatial models of choice and judgment},
  author={Armstrong, David A. and Bakker, Ryan and Carroll, Royce and Hare, Christopher and Poole, Keith T. and Rosenthal, Howard},
  year={2020},
  publisher={Chapman and Hall/CRC}
}

@article{anshelevich2018approximating,
  title={Approximating optimal social choice under metric preferences},
  author={Anshelevich, Elliot and Bhardwaj, Onkar and Elkind, Edith and Postl, John and Skowron, Piotr},
  journal={Artificial Intelligence},
  volume={264},
  pages={27--51},
  year={2018},
  publisher={Elsevier}
}

@article{charikar2024breaking,
  title={Breaking the metric voting distortion barrier},
  author={Charikar, Moses and Ramakrishnan, Prasanna and Wang, Kangning and Wu, Hongxun},
  journal={Journal of the ACM},
  volume={71},
  number={6},
  pages={1--33},
  year={2024},
  publisher={ACM New York, NY}
}

@article{anshelevich2025improved,
  title={Improved metric distortion via threshold approvals},
  author={Anshelevich, Elliot and Filos-Ratsikas, Aris and Jerrett, Christopher and Voudouris, Alexandros A.},
  journal={Artificial Intelligence},
  volume={341},
  pages={104295},
  year={2025},
  publisher={Elsevier}
}

@inproceedings{goel2025metric,
  title={Metric distortion of small-group deliberation},
  author={Goel, Ashish and Goyal, Mohak and Munagala, Kamesh},
  booktitle={Proceedings of the 25th Annual ACM Symposium on Theory of Computing},
  pages={1568--1579},
  year={2025}
}

@article{anshelevich2021ordinal,
  title={Ordinal approximation for social choice, matching, and facility location problems given candidate positions},
  author={Anshelevich, Elliot and Zhu, Wennan},
  journal={ACM Transactions on Economics and Computation},
  volume={9},
  number={2},
  pages={1--24},
  year={2021},
  publisher={ACM New York, NY, USA}
}

@inproceedings{chen2020favorite,
  title={Favorite-candidate voting for eliminating the least popular candidate in a metric space},
  author={Chen, Xujin and Li, Minming and Wang, Chenhao},
  booktitle={Proceedings of the 34th AAAI Conference on Artificial Intelligence},
  pages={1894--1901},
  year={2020}
}

@inproceedings{feldman2016voting,
  title={On voting and facility location},
  author={Feldman, Michal and Fiat, Amos and Golomb, Iddan},
  booktitle={Proceedings of the 2016 ACM Conference on Economics and Computation},
  pages={269--286},
  year={2016}
}

@article{filos2022pareto,
  title={The pareto frontier of inefficiency in mechanism design},
  author={Filos-Ratsikas, Aris and Giannakopoulos, Yiannis and Lazos, Philip},
  journal={Mathematics of Operations Research},
  volume={47},
  number={2},
  pages={923--944},
  year={2022},
  publisher={INFORMS}
}

@article{amanatidis2024allocating,
  title={Allocating indivisible goods to strategic agents: Pure nash equilibria and fairness},
  author={Amanatidis, Georgios and Birmpas, Georgios and Fusco, Federico and Lazos, Philip and Leonardi, Stefano and Reiffenh{\"a}user, Rebecca},
  journal={Mathematics of Operations Research},
  volume={49},
  number={4},
  pages={2425--2445},
  year={2024},
  publisher={INFORMS}
}

@article{gibbard1973manipulation,
  title={Manipulation of voting schemes: a general result},
  author={Gibbard, Allan},
  journal={Econometrica: Journal of the Econometric Society},
  pages={587--601},
  year={1973},
  publisher={JSTOR}
}

@article{anshelevich2008price,
  title={The price of stability for network design with fair cost allocation},
  author={Anshelevich, Elliot and Dasgupta, Anirban and Kleinberg, Jon and Tardos, {\'E}va and Wexler, Tom and Roughgarden, Tim},
  journal={SIAM Journal on Computing},
  volume={38},
  number={4},
  pages={1602--1623},
  year={2008},
  publisher={SIAM}
}

@inproceedings{koutsoupias1999worst,
  title={Worst-case equilibria},
  author={Koutsoupias, Elias and Papadimitriou, Christos},
  booktitle={Annual Symposium on Theoretical Aspects of Computer Science},
  pages={404--413},
  year={1999},
  organization={Springer}
}

@article{downs1957economic,
  title={An economic theory of political action in a democracy},
  author={Downs, Anthony},
  journal={Journal of Political Economy},
  volume={65},
  number={2},
  pages={135--150},
  year={1957},
  publisher={The University of Chicago Press}
}

@article{hotelling1929stability,
  title={Stability in competition},
  author={Hotelling, H.},
  journal={Economic Journal},
  volume={39},
  pages={41--57},
  year={1929}
}

@inproceedings{anshelevich2015approximating,
  title={Approximating optimal social choice under metric preferences},
  author={Anshelevich, Elliot and Bhardwaj, Onkar and Postl, John},
  booktitle={Proceedings of the 29th AAAI Conference on Artificial Intelligence},
  pages={777--783},
  year={2015}
}

@inproceedings{branzei2013bad,
  title={How bad is selfish voting?},
  author={Br{\^a}nzei, Simina and Caragiannis, Ioannis and Morgenstern, Jamie and Procaccia, Ariel},
  booktitle={Proceedings of the 27th AAAI Conference on Artificial Intelligence},
  pages={138--144},
  year={2013}
}

@inproceedings{meir2010convergence,
  title={Convergence to equilibria in plurality voting},
  author={Meir, Reshef and Polukarov, Maria and Rosenschein, Jeffrey and Jennings, Nicholas},
  booktitle={Proceedings of the 24th AAAI Conference on Artificial Intelligence},
  number={1},
  pages={823--828},
  year={2010}
}

@inproceedings{elkind2016complexity,
  title={Complexity of Finding Equilibria of Plurality Voting Under Structured Preferences},
  author={Elkind, Edith and Markakis, Evangelos and Obraztsova, Svetlana and Skowron, Piotr},
  booktitle={Proceedings of the 2016 International Conference on Autonomous Agents and Multiagent Systems},
  pages={394--401},
  year={2016}
}

@inproceedings{bailey2024impact,
  title={Impact of Tie-Breaking on the Manipulability of Elections},
  author={Bailey, James P. and Tovey, Craig A.},
  booktitle={Proceedings of the 23rd International Conference on Autonomous Agents and Multiagent Systems},
  pages={105--113},
  year={2024}
}

@incollection{aziz2019computational,
  title={Computational social choice: The first ten years and beyond},
  author={Aziz, Haris and Brandt, Felix and Elkind, Edith and Skowron, Piotr},
  booktitle={Computing and Software Science: State of the Art and Perspectives},
  pages={48--65},
  year={2019},
  publisher={Springer}
}
%Author, F.: Article title. Journal \textbf{2}(5), 99--110 (2016)

%Author, F., Author, S.: Title of a proceedings paper. In: Editor,
%F., Editor, S. (eds.) CONFERENCE 2016, LNCS, vol. 9999, pp. 1--13.
%Springer, Heidelberg (2016). \doi{10.10007/1234567890}

%Author, F., Author, S., Author, T.: Book title. 2nd edn. Publisher,

%Author, A.-B.: Contribution title. In: 9th International Proceedings
%on Proceedings, pp. 1--2. Publisher, Location (2010)

%LNCS Homepage, \url{http://www.springer.com/lncs}, last accessed 2023/10/25
%\end{thebibliography}
\end{document}